\documentclass[aps,prb,reprint,superscriptaddress]{revtex4-2}

\usepackage{graphicx}
\usepackage{dcolumn}
\usepackage{bm}
\usepackage[colorlinks,linkcolor=blue,anchorcolor=blue,citecolor=blue,urlcolor=blue,filecolor=blue,menucolor=blue,runcolor=blue]{hyperref}
\usepackage{ulem}
\usepackage{gensymb} 
\usepackage{color}
\usepackage{amsmath, amssymb, amsfonts, amsthm}

\newcommand{\gypb}{Gd$_{1-x}$Y$_x$PtBi}

\begin{document}

\title{Effect of Bi-rich inclusions on electrical transport properties in Bi-flux grown half-Heusler RPtBi (R=Sc and Gd)}
\author{Jayashani S. T. Wickramasinghe}
\thanks{These two authors contributed equally}
\affiliation{Department of Physics, Missouri University of Science and Technology, Rolla, Missouri 65409, USA}
\author{Gabriel L. Duncan}
\thanks{These two authors contributed equally}
\affiliation{Department of Physics, Missouri University of Science and Technology, Rolla, Missouri 65409, USA}
\author{Elijah J. Smith}
\affiliation{Department of Physics, Missouri University of Science and Technology, Rolla, Missouri 65409, USA}
\author{Anjana Rajapaksha}
\affiliation{Department of Physics, Missouri University of Science and Technology, Rolla, Missouri 65409, USA}
\author{Halyna Hodovanets}
\affiliation{Department of Physics, Missouri University of Science and Technology, Rolla, Missouri 65409, USA}
\affiliation{Materials Research Center, Missouri University of Science and Technology, Rolla, Missouri 65409, USA}
\author{Hyunsoo Kim}
\email{hyunsoo.kim@mst.edu}
\affiliation{Department of Physics, Missouri University of Science and Technology, Rolla, Missouri 65409, USA}
\affiliation{Materials Research Center, Missouri University of Science and Technology, Rolla, Missouri 65409, USA}

\date{\today}

\begin{abstract}
We investigate the effect of inclusions on the electrical transport properties in half-Heusler RPtBi (R=Sc,Gd) single crystals, grown out of molten Bi.
We determined the chemical composition of the inclusion in the sample using energy-dispersive spectroscopy.
The inclusion consists mainly of Bi with a trace of other elements.
We show unambiguously that the presence of inclusions in RPtBi samples affects their electrical transport properties by exhibiting (i) relatively lower resistivity, especially at low temperatures, and (ii) a cusp-like feature in the field-dependent magnetoresistance at low fields. 
We found that the sample with visible inclusions always exhibits the cusp-like behavior in the field-dependent magnetoresistance, which is absent when the visible inclusion is physically removed from the sample.
We employ a parallel conduction model to explain the observed cusp-like feature in the low-field magnetoresistance under the influence of metallic Bi-rich inclusions. 
\end{abstract}



\maketitle

\section{Introduction}

The half-Heusler compounds RPtBi (R=rare earth) have attracted much attention because of their topological band structure, driven by strong spin-orbit coupling (SOC) \cite{Chadov2010, Lin2010, Xiao2010}.
The band inversion induces $j=3/2$ quasiparticles in the bulk and introduces topological surface states in RPtBi \cite{Brydon2016, Kim2018,Kim2024,Persky2025}. 
Such a metallic surface state in RPtBi can dominate the low-temperature transport \cite{Kim2024} and exhibit 2D quantum mechanical transport phenomena.
The bulk, governed by the quadratically touching bands with $j=3/2$, can induce Weyl nodes \cite{Hirschberger2016} in a magnetic field and exhibit negative magnetoresistance when a magnetic field is applied in the direction of the current, attributed to the chiral anomaly realized in the solid state \cite{Nielsen1983, Son2013, Goswami2015}.
Consequently, they have served as a material platform to study quantum mechanical and topological phenomena, such as the anomalous Hall effect (AHE) \cite{Suzuki2016, Pavlosiuk2020}, the weak antilocalization (WAL) \cite{Hou2015apl, Bhardwaj2018, Zhang2019, Pavlosiuk2021} and the chiral anomaly \cite{Hirschberger2016, Shekhar2018} in transport properties.

The band inversion induces quadratically touching bands in the vicinity of the chemical potential $\mu$ with the $j=3/2$ quasiparticle, which can be described by the Luttinger-Kohn model \cite{Luttinger1955, Dresselhaus1955, Brydon2016}.
In a defect-free RPtBi, $\mu$ is located at the touching point, making it a topological zero-gap semiconductor. 
However, $\mu$ in real materials is usually $\sim 10$ meV below the touching point, and most of the RPtBi compounds are topological semimetals with hole-like carriers with $j=3/2$.
For instance, the Hall effect \cite{Kim2024} and quantum oscillations \cite{Kim2022} in YPtBi are consistent with $\mu\approx 30$ meV below the touching point, making it a semimetal with a small hole-like Fermi pocket.
Therefore, the physical properties of the RPtBi system are highly tunable. 
Canfield et al. \cite{Canfield1991} showed a wide range of electrical transport properties from metallic in YbPtBi to nearly insulating in NdPtBi.
The magnetic GdPtBi shows a large increase in resistivity at low temperatures up to 3-fold compared to that at room temperature \cite{Canfield1991, Hirschberger2016}.
On the other hand, resistivity in YPtBi typically shows a relatively small increase of about 50\% at low temperatures \cite{Canfield1991, Butch2011, Kim2024}, which can depend on the growth conditions \cite{Saraf2026}.
Hirschberger et al. showed that the transport property in GdPtBi can be tuned by Au-doping \cite{Hirschberger2016}.
However, even nominally pure GdPtBi samples can exhibit variation in the temperature dependence of resistivity \cite{Hirschberger2016, Suzuki2016}.
Similar sample dependence in resistivity behavior can be found in ScPtBi \cite{Hou2015apl, Pavlosiuk2021} and YPtBi \cite{Butch2011, Bay2012, Bay2014}.

The sample-dependent transport properties can be even more problematic in quantum mechanical phenomena.
In particular, a cusp-like feature in magnetoresistance, often associated with WAL, was found in YPtBi \cite{Butch2011, Shekhar2015} and ScPtBi \cite{Hou2015apl, Pavlosiuk2021}. 
Butch et al. \cite{Butch2011} found that roughening of the surface can eliminate the feature, which was attributed to WAL.
However, these properties can be influenced by extrinsic factors due to, for example, the presence of undesired phases within the sample, such as inclusions in a single crystal grown by the flux method. 
It is well known that single-crystal RPtBi samples grown out of molten bismuth often contain inclusions of bismuth-rich phases, which may mask the intrinsic transport properties of RPtBi.

In this work, we study the transport properties in half-Heusler RPtBi to shed light on the intrinsic transport properties.
In particular, we investigate the effect of bismuth-rich inclusions on the electrical transport properties by controlling the amount of inclusions in the bismuth flux-grown RPtBi (R=Sc, Gd) samples.
To suppress quantum mechanical effects in the transport properties, we control disorder in GdPtBi by substantial (nominal 25\%) chemical substitution with Y.
Furthermore, we measured temperature-and field-dependent electrical resistance in \gypb~and ScPtBi samples with visible inclusions and remeasure them after removing the inclusions to isolate the contribution from the inclusions.

\section{\label{sec:methods}Methods}

{\it Single crystal growth:} A high-temperature flux growth technique with Bi flux was used to synthesize single crystals of RPtBi (R=Sc, Y, Gd) \cite{Canfield1992, Canfield2009}. Y pieces (99.9\%), Gd pieces (99.99\%), and Pt powder (99.98\%) from Alfa Aesar, Sc pieces (99.9\%), and Bi pieces (99.998\%) from Thermo Scientific were used as starting materials. A starting mixture with a molar ratio of 1 : 1 : 15  of Sc:Pt:Bi, was placed inside the bottom crucible of the Canfield crucible set (CCS) \cite{Canfield2016, Canfield2025}. The CCS was transferred into a fused silica tube, which was then evacuated and filled with ultra-high purity argon gas at 0.25 atm below atmospheric pressure, before it was sealed using an oxygen-hydrogen torch. The sealed ampule was placed in a 50 ml alumina crucible and transferred into a programmable muffle furnace. The temperature was gradually increased to 1423 K at 15 K/h, where it was maintained for 24 h and then slowly cooled to 973 K at 1 K/h. Finally, the growth was centrifuged to decant the excess Bi flux.
A similar procedure was followed in the synthesis of \gypb~for $x$ = 0 and 0.25, but with starting mixtures with an elemental ratio of 1$-$$x$: $x$: 1: 18. These were quickly heated to 1373 K in 4 h, where they were kept for 3 h. The growths were then rapidly cooled to 1173 K in 2 h and slowly cooled to 873 K in 160 h. All growths resulted in small cubic single crystals of RPtBi. It should be noted that \gypb~single crystals were larger compared to ScPtBi single crystals.

{\it X-ray diffraction:} A Rigaku Miniflex 600/600-C benchtop X-ray diffractometer equipped with Cu $K_\alpha$ radiation was used to perform powder X-ray diffraction (XRD) on finely powdered single crystals. Powder XRD data were collected on all samples in the 2$\theta$ range from 20$^\circ$ to 90$^\circ$ with an exposure time of 1 s and a step size of 0.02$^\circ$. GSAS-II software \cite{Toby2013}  was used for the Rietveld refinement of the resulting powder diffractograms, and the lattice parameters were extracted from the refined crystal structure.

{\it SEM and EDS:} In order to verify the composition of the single-crystalline material and inclusions in it, energy-dispersive spectroscopy (EDS) was used, which was carried out using a Thermo Scientific Prisma E Variable Pressure Scanning Electron Microscope (SEM). RPtBi samples with visible inclusions were analyzed, and elemental ratios were obtained by averaging multiple scans. The elemental ratios of the single crystalline phases were normalized to the R element.

{\it Transport measurement:} Samples from each batch were measured twice in two different geometries. We first prepared resistivity samples with visible inclusions, which appear more silvery compared to the host material. 
Their results are marked as "inclusions." 
After transport data were collected using these samples, the visible inclusions in the samples were carefully removed by mechanical polishing.
These samples are labeled as "no inclusions." However, we note that we cannot rule out the presence of small inclusions that are not discernible under the optical microscope or inclusions under the surface.
The electrical resistance was measured with the standard four-probe technique.
A commercial EPO-TEK\textsuperscript{\tiny \textregistered} H20E silver epoxy was used to attach four gold wires to the sample.
Typically, the wire contact resistance varied between 1 and 10 $\Omega$.
For magneto-transport measurements, we used a commercial cryostat, Oxford TeslatronPT, which has a temperature range between 1.5 K and 300 K and is equipped with a superconducting magnet that provided a 9 T magnetic field. 
The samples were mounted on a custom-built stage with low-temperature Apiezon N grease, and the sample space was filled with high-purity helium gas to cool the samples.
We used a commercial lock-in amplifier to determine resistance with a fixed excitation current of 3.16 mA.
The excitation current was varied at low temperatures to check the sample-heating effect due to the contact resistance, and none was observed. 

\section{\label{sec:rd}Results and Discussion}

\subsection{X-ray diffraction of GdPtBi and ScPtBi}

\begin{figure}[t]
\includegraphics[width=0.9\linewidth]{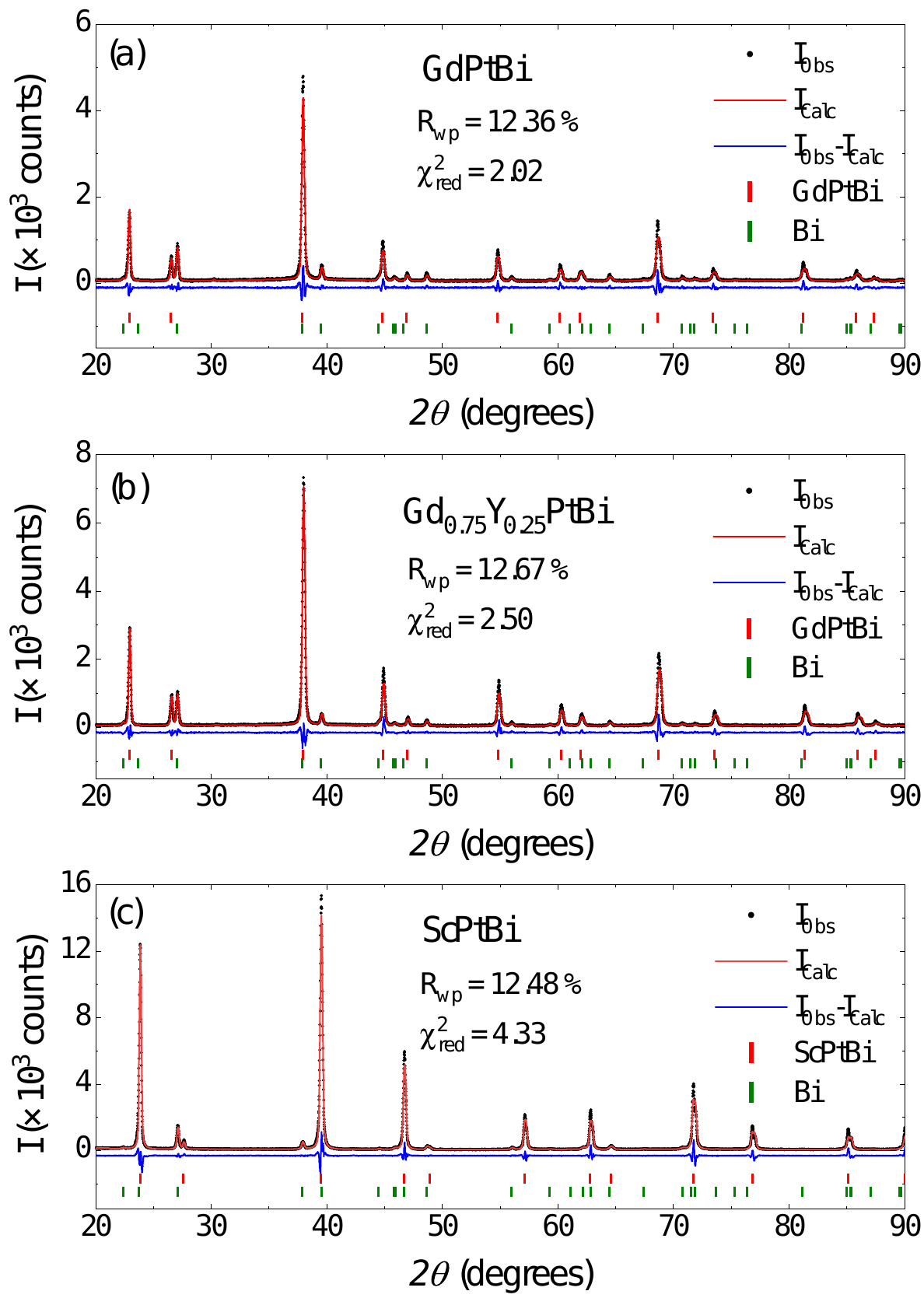}%
\caption{Refined powder X-ray diffractograms of (a) GdPtBi and (b) Gd$_{0.75}$Y$_{0.25}$PtBi and (c) ScPtBi single crystals. The weighted-profile agreement factor, $R_{wp}$, and reduced chi-squared, $\chi^2_{red}$, are given for the final refinement of each diffractogram.}
\label{fig:xrdrptbi} 
\end{figure}

The refined XRD diffractograms of GdPtBi and Gd$_{0.75}$Y$_{0.25}$PtBi are shown in Figs. \ref{fig:xrdrptbi} (a) and \ref{fig:xrdrptbi} (b), respectively. They were refined using GdPtBi \cite{Shekhar2018} and Bi \cite{Li2020} phase data, and both resulted in cubic $F\bar{4}$3$m$ (216) crystal structures with lattice parameters of 6.69 $\text{\AA}$ and 6.68 $\text{\AA}$, respectively. The final refinements yielded weighted-profile agreement factors of $R_{wp}=12.36$\% and 12.67\%, and reduced chi-squared values of $\chi^2_{red}= 2.02$ and 2.50, for GdPtBi and  Gd$_{0.75}$Y$_{0.25}$PtBi, respectively. The multiphase Rietveld refinement of the powder pattern of ScPtBi single crystals, using ScPtBi \cite{Pavlosiuk2021} and Bi \cite{Li2020} phases, is shown in Fig. \ref{fig:xrdrptbi} (c). The crystal structure was refined to be a cubic $F\bar{4}$3$m$ (216) non-centrosymmetric space group with a lattice parameter of 6.44 $\text{\AA}$.
The final refinement statistics for ScPtBi were $R_{wp}=12.48$ \% and $\chi^2_{red}= 4.33$.

\subsection{Energy dispersive spectroscopy}

\begin{figure}
\includegraphics[width=0.9\linewidth]{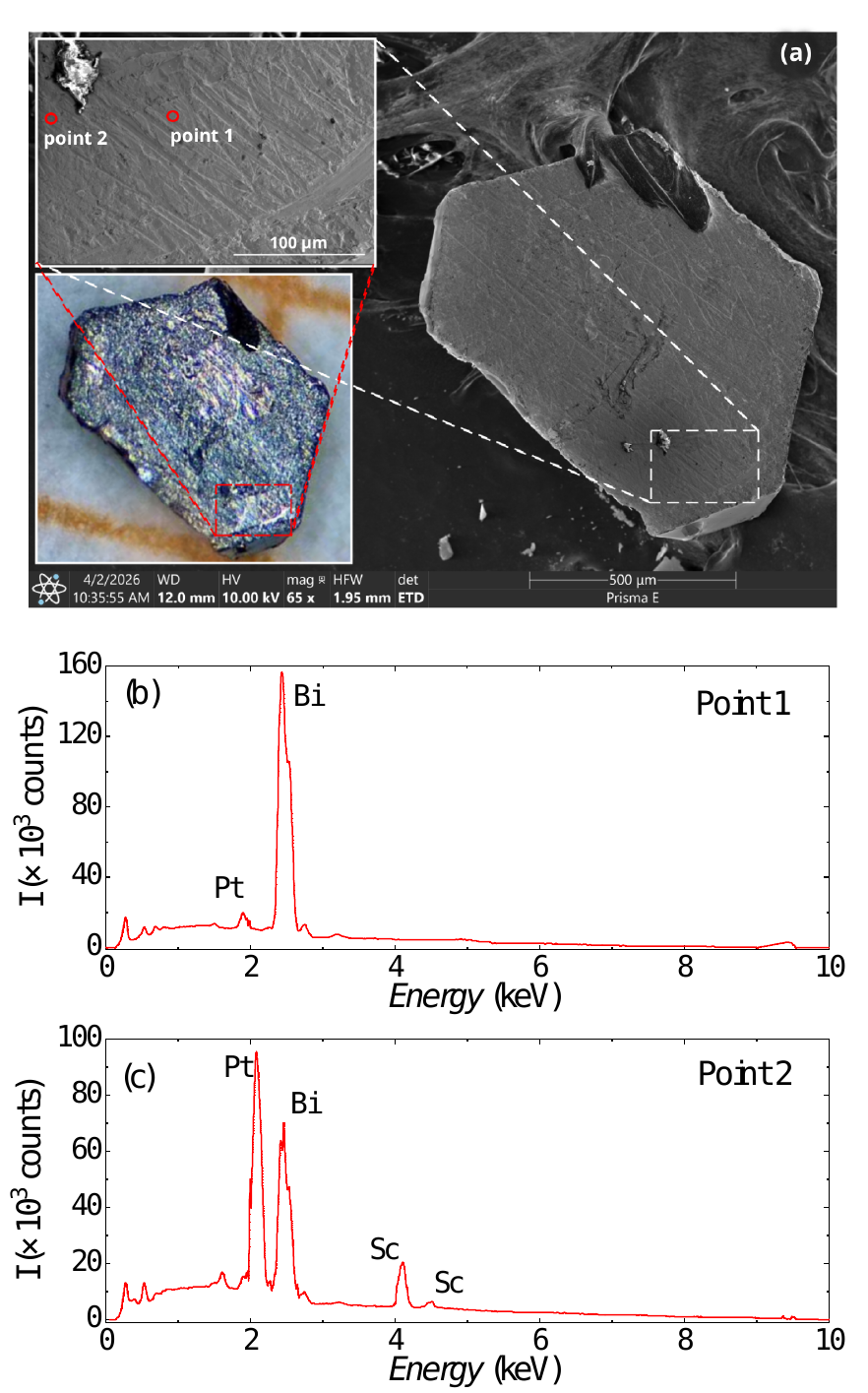}%
\caption{{(a) Scanning electron microscopy (SEM) image of a ScPtBi single crystal with inclusions. An optical image of the crystal with visible inclusions is in the bottom left inset. The top left inset shows one of the EDS scanning areas. Point 1 and point 2 are in an inclusion-rich region and an inclusion-free region, respectively. (b) EDS point scan at point 1. (c) EDS point scan at point 2.}}
\label{fig:edssc} 
\end{figure}

RPtBi single crystals grown using Bi flux contain visible inclusions. The appearance of inclusions in a ScPtBi crystal is shown using the optical image in the bottom left inset of Fig. \ref{fig:edssc} (a). EDS point scans at two points, one in an inclusion area (Point 1) and the other in an inclusion-free area (Point 2), are depicted in Figs. \ref{fig:edssc} (b) and \ref{fig:edssc} (c), respectively. Five scans from regions with no inclusions resulted in an elemental composition of ScPt$_{1.03}$Bi$_{0.99}$, confirming the ScPtBi phase of the grown single crystals. Averaging of point scans at five points in inclusion-rich regions suggests that the inclusions are Bi-rich ($\sim$ 99 $\%$) as is expected from the flux growth.
We note that two probing spots are separated by more than 100 times the EDS beam size, which is less than 1 $\mu$m, and, therefore, the EDS signal from each point well represent their chemical compositions.
The EDS results for inclusions in \gypb~crystals were similar to those of ScPtBi.

\subsection{Electrical transport properties in \gypb}

\subsubsection{Temperature-dependent resistivity with $H=0$}
\begin{figure}
    \centering
    \includegraphics[width=0.8\linewidth]{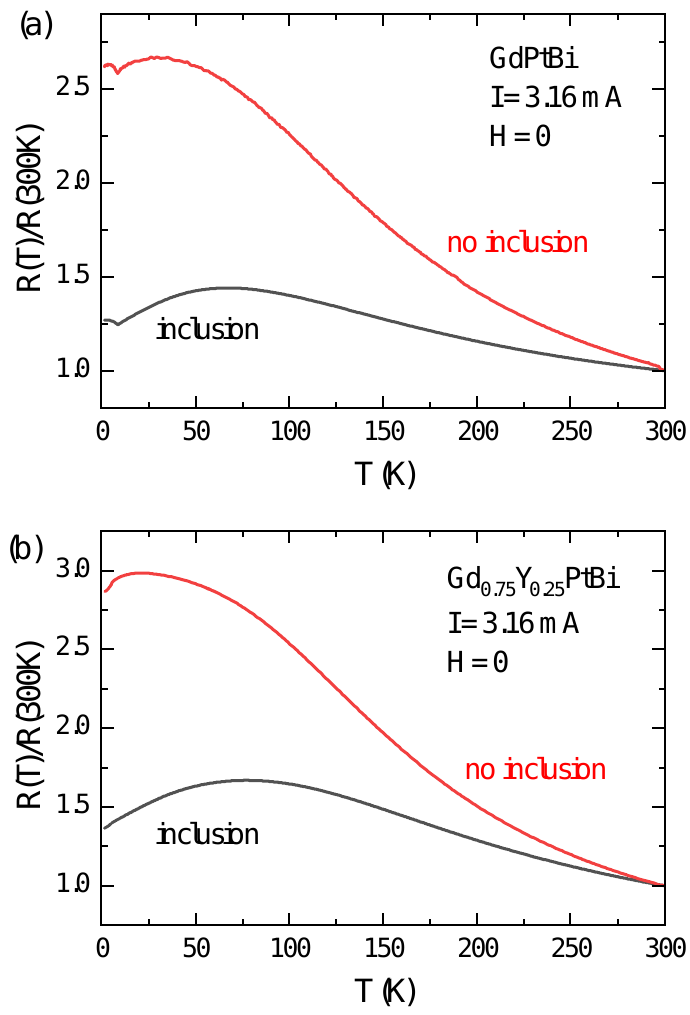}
    \caption{\label{fig:rhozf} Temperature dependence of normalized resistance $R(T)/R(\text{300K})$ in Gd$_{1-x}$Y$_x$PtBi with (a) $x=$0 and (b) $x=$0.25. In each panel, the black and red curves represent data with and without the visible inclusions, respectively. All measurements were performed in the absence of a magnetic field.}
    \label{fig:placeholder}
\end{figure}

In Fig. \ref{fig:rhozf}, we compare the normalized electrical resistance $R(T)/R(300\text{K})$ in \gypb~with $x=$ 0 and 0.25 in the absence of a magnetic field. 
The resistance data taken in samples with and without visible inclusions are shown in black and red, respectively.
All samples, regardless of the presence of visible inclusions, show non-metallic behavior, i.e., a negative $R$ and $T$ relation, near room temperature.
All samples exhibit a local maximum $R_\text{max}$, below which $R(T)$ decreases with decreasing temperature, i.e., metallic behavior.
However, the normalized $R_\text{max}/R(300\text{K})$ shows a significant difference between samples with and without visible inclusions.
In particular, \gypb~with $x=0$ and 0.25 shows a nearly two-fold enhancement of $R_\text{max}/R(300\text{K})$ after removing visible inclusions.
The corresponding temperature $T_\text{max}$ where $R=R_\text{max}$ moves to a lower temperature when the visible inclusions are removed.
The observed $R_\text{max}/R(300\text{K})$ and $T_\text{max}$ values in \gypb~samples are summarized in Table \ref{tab:resis}.
If the effect of inclusions on the electrical transport properties is minor, we do not expect such drastic changes.
It is reasonable to assume that inclusions contribute to electrical transport properties as a highly conductive component, which is evidently more significant at low temperatures where the intrinsic electrical conduction is relatively poor due to a decrease in carrier density \cite{Kim2024}.
In addition, the localized moment of Gd adds an inelastic scattering channel of the conduction electrons and localized $f$-electrons, which can increase at low temperatures. 
At least two samples were measured for each $x$, and they showed consistent results.

It should be noted that Pavlosiuk et al. studied the transport properties in the electron-irradiated pure GdPtBi \cite{Pavlosiuk2025} and found that $R_\text{max}/R(300\text{K})$ is much smaller in the irradiated sample, which is more disordered.
In addition, the feature in resistivity at $T_N$ becomes qualitatively different in the irradiated sample; the feature in $R(T)$ at $T_N$, which is a vertical rise, becomes a kink, and $R(T)$ drops at $T_N$.
This change is likely induced by disorder.
On the other hand, in our pure GdPtBi samples with visible inclusions, the $T_N$ feature remains nearly the same. 
This observation rules out a difference in disorder in the samples with and without inclusions.
However, in our Gd$_{0.75}$Y$_{0.25}$PtBi sample, $R(T_N)$ shows a similar shape as $R(T_N)$ in the irradiated GdPtBi \cite{Pavlosiuk2025}, accompanied by a decrease in $T_N$ from 9 K to 6 K.
The introduction of disorder due to the substitution of Gd with Y is likely responsible for the change in the value of $R(T_N)$ in the Gd$_{0.75}$Y$_{0.25}$PtBi sample.

The estimated resistivity can also be used as an indicator for inclusions with significantly different electrical properties. In our case, the estimated resistivity values for the inclusion-free GdPtBi and Gd$_{0.75}$Y$_{0.25}$PtBi samples are 0.65 and 0.6 m$\Omega$cm, respectively, at room temperature. In contrast, the estimated resistivity in a GdPtBi sample with visible inclusions is only about 0.2 m$\Omega$cm. Such a strong discrepancy can be explained by the presence of highly conductive inclusions within the GdPtBi sample.

\begin{table}[t]
\centering
\caption{Key characteristics in the electrical transport properties with $H=0$ in \gypb~samples with and without visible inclusions.}
\begin{tabular}{l|cc|cc}
\toprule
 Inclusions & \multicolumn{2}{c|}{$R_{max}/R(300\text{K})$} & \multicolumn{2}{c}{$T_\text{max}(\text{K})$} \\
\cline{2-5}
 & $x=0$ & $x=0.25$ & $x=0$ & $x=0.25$ \\
 \hline

With    & 1.44 & 1.67 & 67.23 & 76.91 \\
Without & 2.67 & 2.98 & 26.78 & 21.91 \\
\hline \hline
\end{tabular}

\label{tab:resis}
\end{table}

\subsubsection{Magnetoresistance}
\begin{figure}
    \centering
    \includegraphics[width=0.8\linewidth]{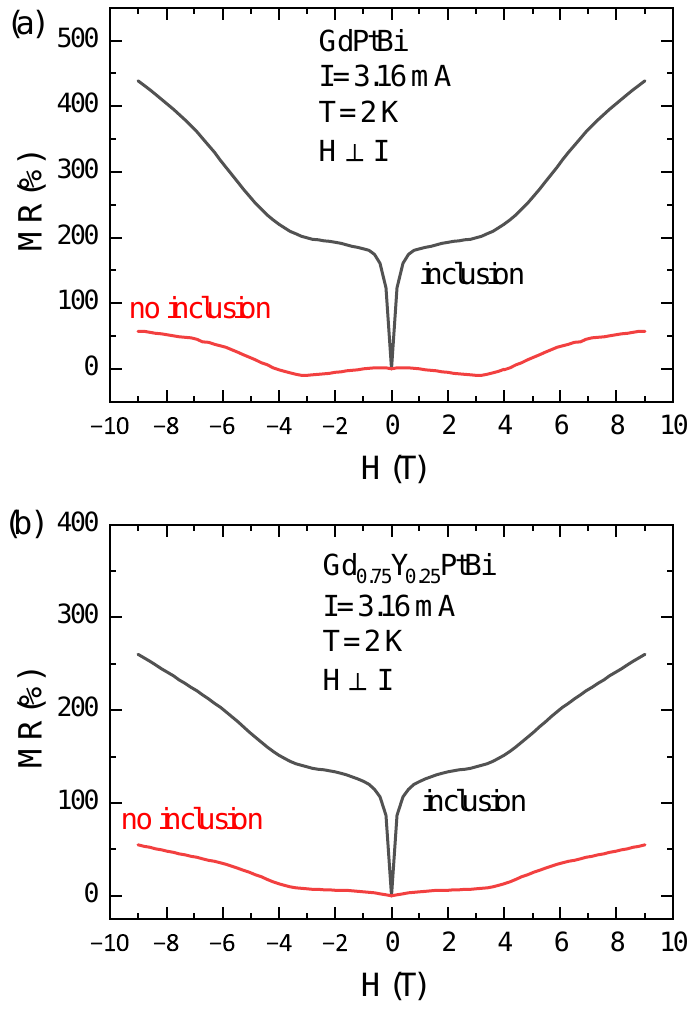}
    \caption{Magnetoresistance (MR) at $T=2$ K in \gypb~with (a) $x=$0 and (b) $x=$0.25. MR is defined in Eq. (\ref{eq:MR}). In each panel, the black and red curves represent data with and without the visible inclusions, respectively.}
    \label{fig:mr}
\end{figure}
Figure \ref{fig:mr} shows the electrical resistance at $T=$ 2 K as a function of the magnetic field in the \gypb~samples with and without inclusions.
We define magnetoresistance (MR) as follows.
\begin{equation}\label{eq:MR}
    \text{MR } = \frac{R(H)-R(0)}{R(0)}\times 100~ \%
\end{equation}
An external magnetic field is applied perpendicular to both the sample surface and the electrical current.
The antisymmetric contribution from Hall resistivity, due to the small misalignment of voltage contacts, has been removed by symmetrizing resistances which were collected continuously between $+9$ and $-9$ T. 
In panel (a), a sudden rise in MR with field, nearly a 200\% increase within 1 T, is pronounced in the pure GdPtBi sample with visible inclusions (black curve).
Such a sharp cusp-like feature in the low magnetic field region is often attributed to WAL in SOC-driven topological materials, which arises from the quantum mechanical interference effect \cite{Hikami1980}.
To isolate the contribution from inclusions, we measured MR in the sample without visible inclusions. Surprisingly, the WAL-like feature is absent in this inclusion-free sample, as shown in the red curve in the same panel.

A substantial impurity level can generally destabilize the quantum mechanical effect. Therefore, significant Y-substitution will introduce enough impurities to suppress the interference effect.
However, as shown in Fig. \ref{fig:mr}(b), the MR of the Gd$_{0.75}$Y$_{0.25}$PtBi with inclusions still exhibits a very sharp WAL-like feature, which accounts for nearly half the total variation of its MR up to 9 T.
On the contrary, samples without visible inclusions do not show this feature, suggesting the inclusion is responsible for the WAL-like feature in both \gypb~samples.
We note that it is natural to expect Bi-contamination in the Bi-flux-grown single crystals. The observed WAL-like behavior is likely due to the macroscopic inclusions rather than the isolated microscopic defects related to Bi, which act as scattering centers without inducing any crossover behavior.
A similar observation was made by Butch et al. \cite{Butch2011}, where the WAL-like feature was removed by roughening the surface.

For both $x=0$ and 0.25, the samples with and without the inclusion show symmetric concave features around $\pm 3$ T, which are still present and simply vertically shifted when the inclusion is eliminated, suggesting they originate from intrinsic properties of \gypb.
These features are likely due to magnetism in GdPtBi, and a similar feature was observed in previous works \cite{Hirschberger2016, Suzuki2016, Pavlosiuk2025}.

We note that the effect of the Bi-rich inclusions on the Hall measurement was also investigated, and we found that there is no apparent effect of the inclusions on the field-dependent Hall voltage.

\subsection{Electrical transport properties in ScPtBi}
\begin{figure}
    \centering
    \includegraphics[width=0.8\linewidth]{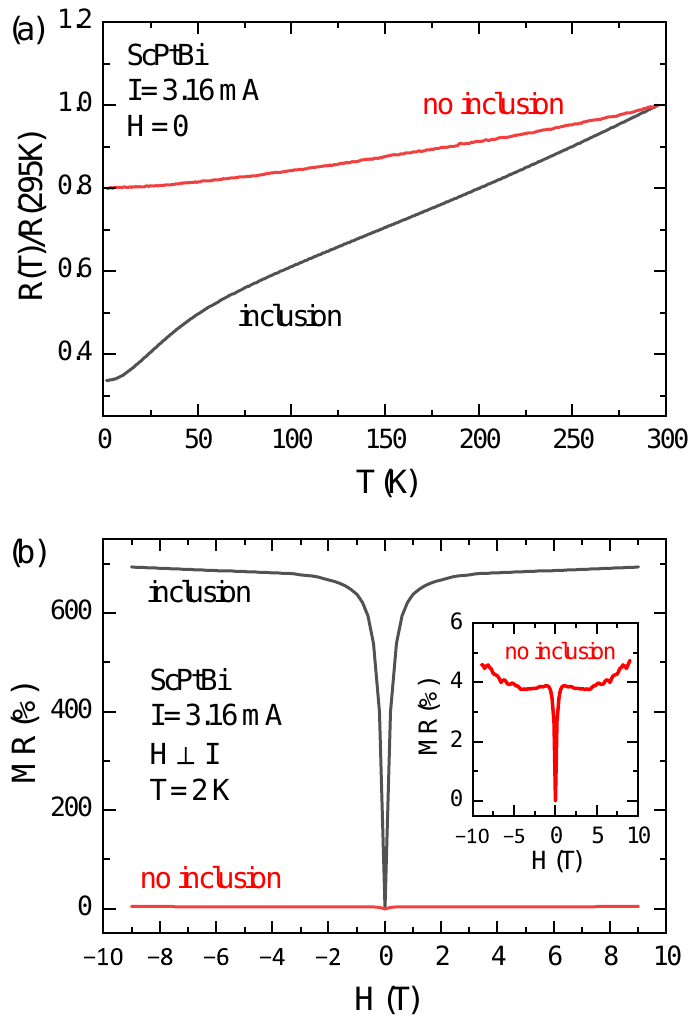}
    \caption{Transport properties in ScPtBi samples with and without visible inclusions. Panel (a) normalized electrical resistance $R(T)/R(295\text{K})$ in the absence of an applied magnetic field.  Panel (b) magnetoresistance (MR) at $T=2$ K with a magnetic field applied perpendicular to the electrical current. Inset: Zoom-in of MR in the sample without the visible inclusion.}
    \label{fig:spb}
\end{figure}

The existence of localized magnetic moments in \gypb~may complicate the interpretation of the effect of inclusions in the sample because of non-monotonic behavior in MR. 
Thus, RPtBi samples with non-magnetic R, such as Sc, Y, La, and Lu, would be ideal compounds to test this assumption.
To study the effect of the Bi-rich inclusion in such compounds, we repeated the same procedure used for GdPtBi with ScPtBi, the first member of RPtBi, which does not contain any localized moments. 
Furthermore, multiple previous works, including Refs. \cite{Hou2015apl, Pavlosiuk2021}, reported the observation of WAL in their samples, which makes ScPtBi the ideal Bi-flux grown half-Heusler compound to investigate the influence of the inclusion on the quantum mechanical transport properties in topological semimetals.

Figure \ref{fig:spb} summarizes our observation of the electrical transport properties of ScPtBi samples with and without visible inclusions.
Panel (a) shows normalized resistance as a function of temperature $R(T)/R(295\text{K})$, where the sample with visible inclusions is metallic and exhibits a shoulder-like feature near 50 K, which is often observed in a correlated metal \cite{Naren2008, Kim2024}.
A similar feature was seen in ScPtBi in a previous work \cite{Pavlosiuk2021}, but its origin is unknown.
We prepared another sample with no visible inclusions and measured $R(T)$.
While $R(T)$ in this nominally inclusion-free sample is still metallic, the residual resistivity ratio $R(T)/R(295\text{K})$ is reduced from 2.9 to 1.25, and notably the shoulder-like feature is absent.
$R(T)$ in this inclusion-free sample is consistent with the result by Hou et al. \cite{Hou2015apl}.
We note that its metallic behavior makes ScPtBi a rare example of the half-Heusler RPtBi with a metallic $R(T)$ along with YbPtBi \cite{Fisk1991, Canfield1991}.

To investigate the effect of inclusions on MR, we measured the resistance as a function of the magnetic field. Figure \ref{fig:spb}(b) shows the MR between $\pm 9$ T at $T=2$ K in ScPtBi samples with and without visible inclusions, shown in black and red, respectively.
The sample with visible inclusions shows a large cusp-like feature in the low-field region, and the change in MR by this feature is responsible for nearly the entire MR, which is about 700\%.

On the contrary, the sample without visible inclusion shows significantly weaker MR with an overall change of less than 5\%.
This nominally inclusion-free sample also shows a small but sharp rise in the low-field region, which we display in the inset.
This change in low-field MR is comparable to a similar feature seen in YPtBi \cite{Butch2011}. 
We studied four ScPtBi samples, and they all exhibit a cusp-like feature at low field.
Further investigation is necessary to confirm whether the observed WAL in ScPtBi is of an intrinsic or extrinsic nature, because the nominally inclusion-free sample may contain small inclusions under the surface.

\subsection{$\Delta$MR vs. Inclusion fraction}
\begin{figure}[t]
    \centering
    \includegraphics[width=0.99\linewidth]{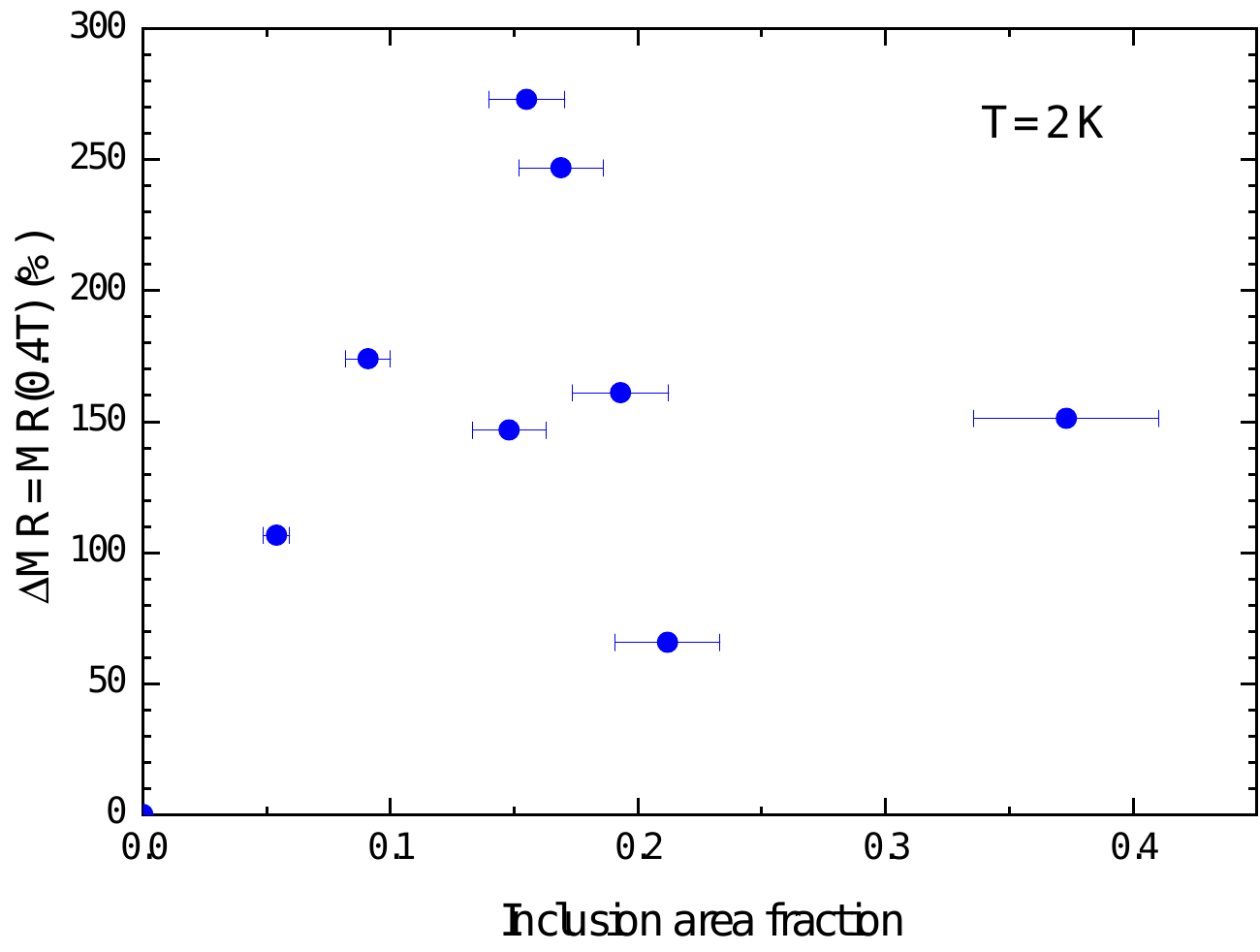}
    \caption{$\Delta$MR vs. area fraction of the visible inclusion on the surface of samples.}
    \label{fig:frac}
\end{figure}

The amount of inclusion would affect the low-field MR, and their correlation would provide insights into the effect of inclusions on the transport properties in RPtBi. We have estimated the area fraction of the Bi-inclusions in 8 (Gd,Y)PtBi samples and sought a correlation with the WAL-like feature at low fields, represented by $\Delta$MR. Due to the irregular shape of the inclusions, we applied a conservative 10\% error after estimating the inclusion area by assuming the closest rectangles. Here, we assumed the thickness of the inclusion is a minor factor. $\Delta$MR was determined by the difference in MR between MR(0.4 T) and MR(0 T). However, we did not find a clear correlation, although there is a general positive trend, as shown in Fig. 6. We believe that the 3D shape of the inclusion is severely irregular and, therefore, the area fraction determined on the surface may not represent the volume fraction of the inclusions. Furthermore, multiple inclusions often exist in a sample, some of which are present under the surface, which makes the estimation of the amount of the inclusion challenging. Therefore, establishing a correlation between the volume fraction and $\Delta$MR is not plausible with single-crystal samples grown by the Bi self-flux method.

\section{Discussion}

\begin{figure}[t]
    \centering
    \includegraphics[width=0.99\linewidth]{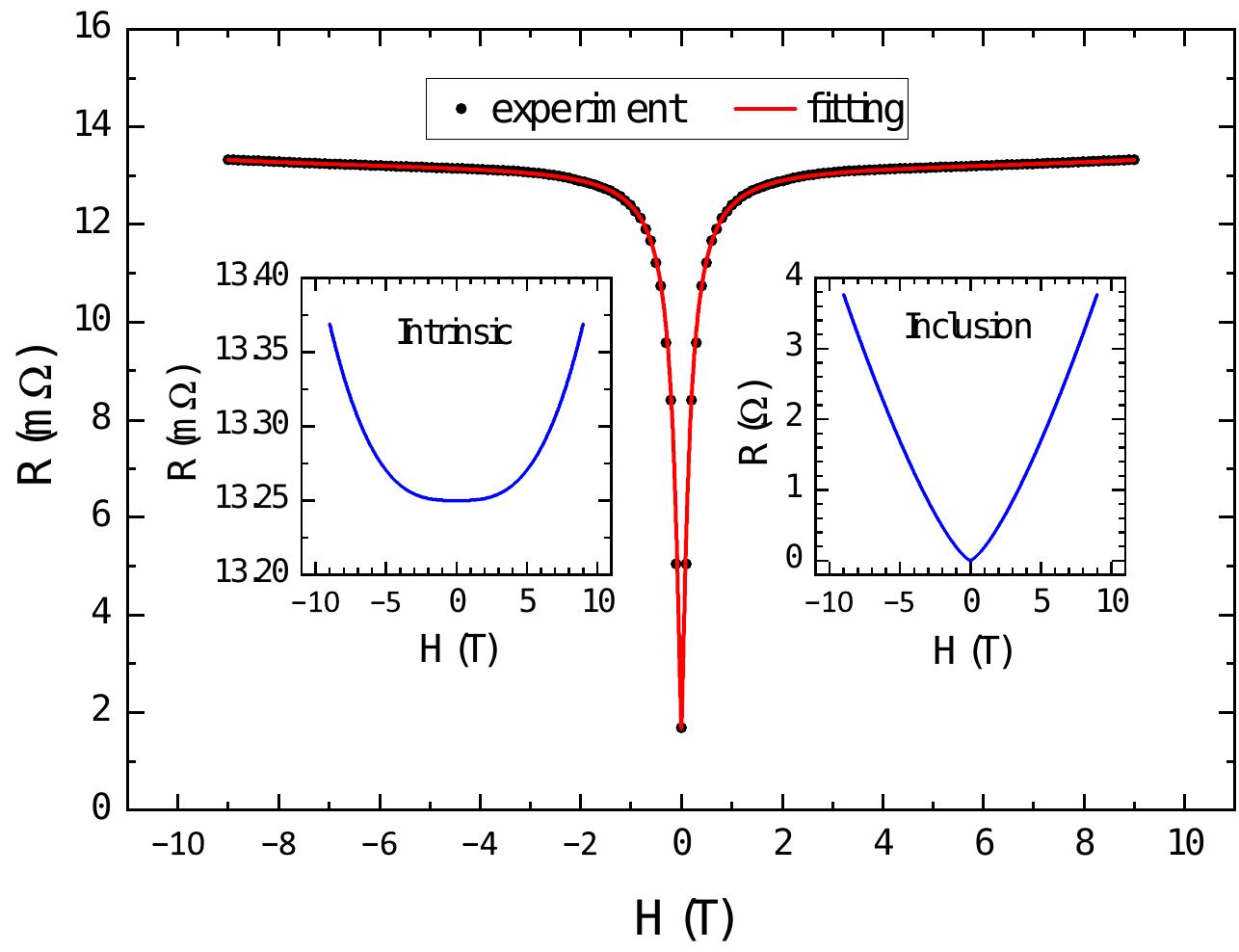}
    \caption{Two-channel parallel conduction model fit to magnetoresistance in ScPtBi. Main panel: solid symbols represent experimental magnetoresistance $R(H)$, and the red line represents the model fit with Eq. (\ref{eq:fit}). Inset: the left and right insets show $R(H)$ from the host materials and inclusions, respectively.}
    \label{fig:fit}
\end{figure}

The signature of bismuth-rich inclusions in RPtBi appears in various transport measurements, and its most prominent effect is the WAL-like feature in MR, which was observed in both ScPtBi and GdPtBi samples with visible inclusions.
In such samples, the measured electrical resistance is the consequence of a complex multi-channel transport process.
The bismuth-rich (99\%) inclusion can be highly conducting \cite{Kukkonen1977}, and its resistance can rapidly increase with a magnetic field \cite{Fauque2009, Collaudin2015}.
Whereas the resistivity of RPtBi half-Heusler compounds is typically $\sim\text{m}\Omega$ at low temperatures \cite{Butch2011, Hirschberger2016}, the residual resistivity of bismuth can be sub-$\mu\Omega$cm \cite{Kukkonen1977}.
Hence, the measured resistance is dominated by metallic inclusions at low magnetic fields or semimetallic host RPtBi materials at high fields at low temperatures.
The cross-over behavior would depend on the volume ratio of the inclusion to the host, and it may mimic the WAL when it occurs at low fields.
We used the simplest model with two parallel conduction channels and fit the model to the longitudinal resistance of ScPtBi as a function of the magnetic field $R(H)$ at $T=2$ K.
\begin{equation}\label{eq:fit}
    \frac{1}{R_\text{meas}(H)} = \frac{1}{R_\text{int}(H)}+\frac{1}{R_\text{inc}(H)}
\end{equation}
where $R_\text{meas}$ is the measured resistance, and $R_\text{int}$ and $R_\text{inc}$ are hypothetical field-dependent intrinsic resistances of host materials and inclusions, respectively. We assumed that they both follow $R(H)=R_0+aH^n$, where $R_0$, $a$, and $n$ are determined with least-squares fitting.
We found that this simplest model can fit the experimental data nearly perfectly, and the fitting result is consistent with our reasoning above.
The best-fitting parameters are presented in Table \ref{tab:fitting}.
We note that the fitting result is consistent with the two-channel conduction from a normal metal and inhomogeneous materials \cite{Dreizin1973}. However, we do not intend to claim this scenario because of the complexity of the real situation with the inclusions.

Figure \ref{fig:fit} shows our least-squares fitting results in ScPtBi.
We fit the model, Eq. (\ref{eq:fit}), to $R(H)$ in the ScPtBi sample with the inclusion, shown in Fig. \ref{fig:spb}(b).
In the main panel of Fig. \ref{fig:fit}, the solid symbols represent the experimental $R_\text{meas}(H)$, and the red line represents the best-fitting result.
The determined $R_\text{int}$ and $R_\text{inc}$ are shown in the left and right insets, respectively.
The contribution from $R_\text{int}$ to the measured $R(H)$ dominates the higher-resistance part observed at magnetic fields above $\sim$2 T, and its total variation is only $\sim$1\%, which is consistent with what we observed in the sample without visible inclusions if we can exclude the sharp low-field feature shown in the inset to Fig. \ref{fig:spb}(b).
On the other hand, the contribution from inclusions exhibits a significant increase in $R(H)$ with the field, and the high magnetoresistance becomes insignificant at the magnetic field above the crossover field.
Although the simple two-channel model fits perfectly to the observed $R_\text{meas}(H)$, we note that in real situations the transport process is more complicated.
Importantly, conduction through the metallic surface state due to the topological nature of RPtBi needs to be considered at low temperatures, which is beyond the scope of this work.

\begin{table}[t]
\begin{ruledtabular}
\begin{tabular}{c|ccc}
 & $R_0$ (m$\Omega$) & $a$ (m$\Omega$/T$^n$) & $n$ \\
\colrule
$R_\text{int}$ & 13.25 & $1.63\times 10^{-4}$ & 3.00 \\
$R_\text{inc}$ & $1.919$ & 188.3 & 1.36\\
\end{tabular}
\end{ruledtabular}
\caption{\label{tab:fitting}Fitting results for the two-channel parallel conduction model, using Eq. (\ref{eq:fit}), in a ScPtBi sample with visible inclusions. The fitting curves are presented in Fig. \ref{fig:fit}.}
\end{table}

\section{Summary and conclusions}
We investigated the effects of bismuth-rich inclusions on the electrical transport properties of half-Heusler RPtBi compounds, grown out of molten bismuth. 
We determined the chemical composition of the inclusion with EDS.
By comparing samples of Gd$_{1-x}$Y$_x$PtBi ($x=0$ and $x=0.25$) and ScPtBi with and without inclusions, it is evident that the inclusions significantly alter electrical transport behavior. These alterations include reduced low-temperature resistivity relative to that at room temperature and a cusp-like feature in the low-field magnetoresistance, which can be mistaken for weak anti-localization (WAL). 
Some measurement results from a nominally inclusion-free sample still exhibit inclusion behavior in its transport properties, suggesting that subsurface inclusions can be present. 
These results highlight the importance of proper sample preparation when studying Half-Heusler samples, as bismuth inclusions can mimic quantum transport behavior. 
We employed a parallel conduction model to explain the cusp-like feature observed in the magnetoresistance due to the presence of a highly conductive bismuth-rich inclusion with exceptionally high magnetoresistance.

We focused on the effect of inclusions on longitudinal resistance in this work, and we showed that the presence of inclusions significantly affects the results.
We believe that other measurements can also be affected by inclusions, and careful investigation needs to be conducted to understand how the bismuth-rich inclusions affect other properties of RPtBi. 

\section{acknowledgments}
The authors thank Pavlo Sukhachov for insightful discussions. 
H.K. and G.D. are grateful for the support from the Opportunities for Undergraduate Research Experience (OURE) program at Missouri S\&T.
J.S.T.W. and H.H. were supported by the NSF Award No. DMR-2316869.
The research was supported by NSF Award No. DMR-2418630. 

\section{Data Availability Statement }
The data that support the findings of this article are available upon request to the corresponding author. 

%

\end{document}